\documentclass[reprint,amsmath,amssymb,aps,pra]{revtex4-2}
\usepackage[backref=none]{hyperref}
\usepackage{graphicx}
\usepackage{dcolumn}
\usepackage{comment}
\usepackage{lipsum}
\usepackage{xcolor}
\usepackage{tikz}
\usepackage{physics}
\usepackage{bm}
\usepackage{soul}

\newcommand{\Id}{\mathbb I}

\newcommand{\trans}{\mathsf T}

\usetikzlibrary{arrows.meta,positioning}
\begin{document}

\preprint{APS/123-QED}

\title{Non-Gaussianity from a Gaussian Quantum Switch}
\author{Simon Dengis$^{1}$}
\email{simon.dengis@lkb.upmc.fr}
\author{Valentina Parigi$^{1}$}
\email{valentina.parigi@lkb.upmc.fr}
\author{Mattia Walschaers$^{1}$}
\email{mattia.walschaers@lkb.upmc.fr}

\affiliation{
 $^{1}$Laboratoire Kastler Brossel, Sorbonne Université, CNRS, ENS-Universit\'e PSL, Collège de France, 4 Place Jussieu, 75005 Paris, France}

\begin{abstract}
Gaussian operations preserve the Gaussian character of quantum states when applied in a definite causal order. Here, we show how a quantum switch can coherently superpose two causal orders of Gaussian unitaries and generate non-Gaussian states with negative Wigner functions. We derive a necessary and sufficient criterion for non-Gaussianity, valid for arbitrary multimode Gaussian unitaries and pure Gaussian input states, expressed in terms of the group commutator and the stabilizer of the initial state. We further show that control-target entanglement is necessary and sufficient for Wigner negativity in both post-selected outputs, and reformulate the criterion within the symplectic phase-space representation. In the weak-operation regime, we show that the Lie bracket of the Gaussian generators induces effective single- and two-photon addition processes. Our results provide a general framework for understanding and engineering non-Gaussian quantum states through coherent superpositions of Gaussian operations.
\end{abstract}

\maketitle
\textit{Introduction.} Continuous-variable (CV) quantum systems, in which
information is encoded in the quadratures of bosonic modes, provide a
scalable platform for quantum information processing, with large entangled
states generated deterministically~\cite{Braunstein2005,Weedbrook2012,Fabre2020}.
In this setting, Gaussian states and operations play a central role. They are
experimentally accessible and fully described by their first and second
moments. This simplicity also limits their power. Protocols built only from
Gaussian states, operations and measurements can be simulated efficiently on a
classical computer~\cite{Bartlett2002}. In broad classes of continuous-variable quantum protocols, Wigner negativity is a key resource for escaping efficient classical simulation~\cite{Mari2012,Veitch2013}. Non-Gaussian operations are also needed for CV entanglement
distillation~\cite{Eisert2002,Fiurasek2002,Giedke2002} and for fault-tolerant
bosonic encodings~\cite{Gottesman2001}. Engineering non-Gaussian states is
therefore a central task in CV quantum
technologies~\cite{Lvovsky2020,Walschaers2021}. In optics, the standard route
relies on conditional operations such as heralded photon subtraction and
addition~\cite{Zavatta2004,Ourjoumtsev2006,Ra2020}. There, the non-Gaussianity
is supplied by a non-Gaussian measurement.

A different way of combining quantum operations is to control their order. The process-matrix framework showed that quantum mechanics admits
correlations without a definite causal order~\cite{Oreshkov2012}, a notion
that also arises for spacetimes in superposition~\cite{Fedida2025}. Its
best-known realization is the quantum switch~\cite{Chiribella2013}, in which a
control qubit coherently superposes the two orders in which a pair of
operations acts on a target system. Superposing causal orders has been reported
to yield advantages in channel discrimination~\cite{Chiribella2012},
computation~\cite{Araujo2014}, communication~\cite{Ebler2018},
metrology~\cite{Zhao2020} and thermodynamics~\cite{Felce2020}. Several of these
proposals have been demonstrated with photons~\cite{Procopio2015,Rubino2017,
Goswami2018,Yin2023,Rozema2024}. It has been debated whether such advantages
come from causal indefiniteness itself or, more generally, from coherent control
of quantum operations~\cite{Guerin2019,Abbott2020, deLaHamette2025}. This debate makes it
important to identify precisely which structural features of the switch matter
for a given task.

Most work on the quantum switch concerns finite-dimensional systems, although
indefinite causal structures have also been formulated for continuous
variables~\cite{Giacomini2016}. Recently, it was proposed that a quantum switch of Gaussian operations can produce a non-Gaussian state~\cite{Koudia2021}, with even more recent applications to multiparameter estimation~\cite{Das2026}. Neither work establishes when a switch of Gaussian operations yields a non-Gaussian output. Non-convexity alone does not suffice \cite{Koudia2021}, as two displacements show. This raises a general question: Which pairs of Gaussian operations, acting on which Gaussian states, produce
non-Gaussian outputs, and through which physical mechanism? A natural guess is
that the two operations only need to be noncommuting. We will show that it is not sufficient.

In this Letter, we answer this question for arbitrary multimode Gaussian
unitaries and pure Gaussian input states. We show that post-selection of the
control qubit gives access to the anticommutator and commutator of the two
operations. This links the switch to earlier experimental probes of quantum
commutation rules~\cite{Parigi2007}. We derive a necessary and sufficient
criterion for non-Gaussianity: the output is non-Gaussian if and only if the
group commutator $K = U_A^\dagger U_B^\dagger U_A U_B$ lies outside the
stabilizer group of the initial state. We recast this criterion as a direct test on
the symplectic matrix and displacement vector of $K$. We further prove that
Wigner negativity in the post-selected outputs is equivalent to entanglement
between the control and the target before the measurement. This places the
non-Gaussian resource in the hybrid qubit-CV correlations created by the
switch. Finally, in the regime of weak operations, the Lie bracket of the
Gaussian generators gives an effective generator that acts as single- or
two-photon addition on the input state. This explains the structure of the
resulting non-Gaussian states.

\begin{figure*}
    \centering
    \includegraphics[width=\textwidth]{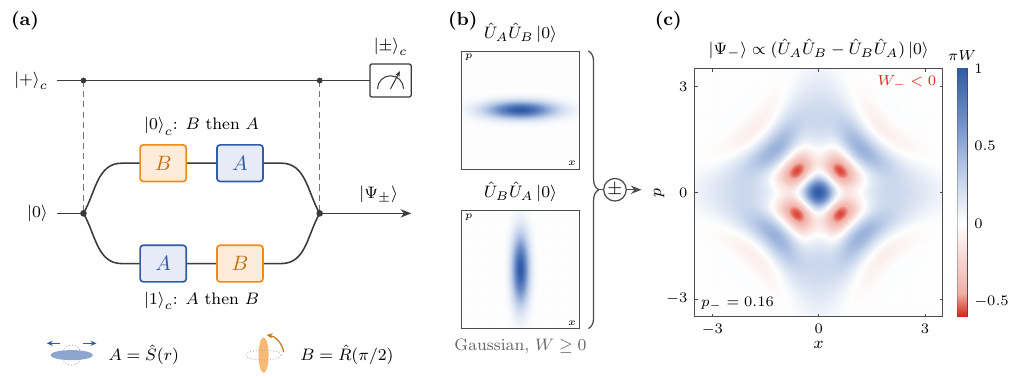}
    \caption{\textbf{Non-Gaussianity from a quantum switch of Gaussian operations.}
(a)~A control qubit prepared in $\ket{+}_c$ sends the target mode, initially in the vacuum,
through two Gaussian black boxes in a superposition of the two orders: $B$ then $A$ if the control is $\ket{0}_c$, $A$ then $B$ if it is $\ket{1}_c$.
Each box acts once in each order. Here $A=\hat S(r)$ is a squeezer (with $r=\ln 2$) and
$B=\hat R(\pi/2)$ a rotation of phase space.
(b)~Each causal order alone yields a pure Gaussian state with a positive Wigner function.
(c)~Measuring the control in $\ket{\pm}_c$ superposes the two orders. The $-$ outcome, obtained with
probability $p_-=(1-\mathrm{Re}\,\kappa)/2$, yields a coherent superposition of two orthogonally
squeezed states whose Wigner function takes negative values (red).
Panels (b) and (c) share the same color scale.}
    \label{Fig1}
\end{figure*}

\textit{Theoretical framework.} We consider a quantum
switch~\cite{Chiribella2013,Oreshkov2012} acting on an $N$-mode
continuous-variable system~\cite{Braunstein2005,Weedbrook2012,Giacomini2016},
initially prepared in a pure Gaussian state $|\psi_G\rangle$. The switch
coherently superposes the two possible causal orders of Gaussian unitary
operations $U_A$ and $U_B$, whose generators are at most quadratic in the
bosonic quadrature operators~\cite{Weedbrook2012,Serafini2017}. The causal
order is controlled by an ancillary qubit, initially prepared in the
superposition $|+\rangle_c=(|0\rangle_c+|1\rangle_c)/\sqrt{2}$. In an
interferometric implementation, this control degree of freedom can be encoded
in two paths, coherently populated by a balanced beam
splitter~\cite{Procopio2015,Rubino2017,Goswami2018,Rozema2024}. The two paths
implement the operations in opposite orders before being recombined (see
Fig.~\ref{Fig1} (a)). The switch can be realized on hybrid platforms in which a qubit controls
Gaussian operations on a bosonic mode \cite{Koudia2026}, such as trapped ions or circuit QED~\cite{RodriguezLara2026},
where qubit-conditional Gaussian operations are well established~\cite{Fluhmann2019,Eickbusch2022}.

The joint state of the control and target systems after the switch reads
\begin{equation}\label{bigPhi}
    |\Phi\rangle =
    \frac{1}{\sqrt{2}}
    \left(
    |0\rangle_c \otimes U_AU_B|\psi_G\rangle
    +
    |1\rangle_c \otimes U_BU_A|\psi_G\rangle
    \right).
\end{equation}
Projective measurement of the control qubit in the basis
$|\pm\rangle_c=(|0\rangle_c\pm|1\rangle_c)/\sqrt{2}$
then prepares the conditional target states
\begin{equation}
    |\Psi_\pm\rangle =
    \frac{|\psi_1\rangle\pm|\psi_2\rangle}
    {\sqrt{2(1\pm\operatorname{Re}\kappa)}},
    \label{eq:switch_output}
\end{equation}
where $|\psi_1\rangle=U_AU_B|\psi_G\rangle$,
$|\psi_2\rangle=U_BU_A|\psi_G\rangle$, and
$\kappa=\langle\psi_2|\psi_1\rangle$.
The corresponding post-selection probabilities are 
$p_\pm=(1\pm\operatorname{Re}\kappa)/2.$
Both $|\psi_1\rangle$ and $|\psi_2\rangle$ are pure Gaussian states, since
Gaussian unitaries preserve Gaussianity~\cite{Weedbrook2012,Serafini2017}.
Nevertheless, their coherent superposition need not remain Gaussian, as
illustrated by optical Schr\"odinger cat
states~\cite{Ourjoumtsev2007,Walschaers2021} (see also Fig.~\ref{Fig1} (b) and (c)).

To determine when the output remains Gaussian, we introduce the group
commutator $K=U_A^\dagger U_B^\dagger U_AU_B$,
which is invariant under independent global phase transformations of $U_A$
and $U_B$.
Using $U_AU_B=U_BU_AK$, the conditional output states can be recast as
\begin{equation}
    |\Psi_\pm\rangle =
    \frac{U_BU_A(K\pm\mathbb{I})|\psi_G\rangle}
    {\sqrt{2(1\pm\operatorname{Re}\kappa)}},
    \label{eq:Psipmout}
\end{equation}
with $\kappa=\langle\psi_G|K|\psi_G\rangle$.
This expression isolates the role of the noncommutativity of the two
operations. Indeed, $U_BU_A$ is a Gaussian unitary and therefore cannot alter
the Gaussian or non-Gaussian character of a state. Consequently, any
non-Gaussianity in the conditional output must originate from the coherent
superposition $(K\pm\mathbb{I})|\psi_G\rangle$. The non-Gaussianity thus originates from the coherent control and is revealed by measuring the qubit in the $|\pm\rangle_c$ basis.

Equivalently, the two conditional outputs are obtained through
\begin{equation}
    |\Psi_+\rangle
    \propto\{U_A,U_B\}|\psi_G\rangle,
    \qquad
    |\Psi_-\rangle
    \propto[U_A,U_B]|\psi_G\rangle.
\end{equation} 
Thus, post-selection on the control qubit provides
access to the anticommutator and commutator of the two operations,
respectively. The same principle underlies single-photon interference schemes
that coherently superpose two sequences of photon addition and subtraction to
probe the bosonic commutation
relation~\cite{Kim2008,Parigi2007,Zavatta2009}. There, the superposed
operations are themselves non-Gaussian. Here, by contrast, each individual
unitary is Gaussian, yet these coherent combinations are generally not
Gaussian operations. Equation~(\ref{bigPhi}) is a special case of coherent control, in which a qubit selects
which of two Gaussian unitaries, here $V_1=U_AU_B$ or $V_2=U_BU_A$, acts on
the target. Our results therefore extend to any such scheme, with $K$ replaced
by $V_2^\dagger V_1$. What is specific to the switch is that both branches use
the same two operations, in opposite orders. The relevant unitary $K$ thus
measures how much $U_A$ and $U_B$ fail to commute. By contrast, coherently
controlling $U_A$ and $U_B$ themselves involves $U_B^\dagger U_A$, which
differs from the identity already at first order. Moreover,
$K$ does not depend on the global phases of $U_A$ and $U_B$, so the outputs of
the switch are fixed by the two operations alone. This is not the case when
two unknown operations are placed under coherent control: the outputs then
depend on phases set by the implementation~\cite{Abbott2020}.

\textit{Results.} Equation~(\ref{eq:Psipmout}) allows us to establish an exact criterion for the Gaussianity of the conditional output. A fundamental property of pure Gaussian states is that a nontrivial superposition of two such states is Gaussian if and only if they are proportional (see Appendix A for a proof based on the Bargmann representation~\cite{Bargmann1961,Chabaud2020}). Since $K$ is itself a Gaussian unitary, both $|\psi_G\rangle$ and $K|\psi_G\rangle$ are pure Gaussian states. Applying this result to Eq.~(\ref{eq:Psipmout}), we obtain
\begin{equation}\label{eq:theorem}
    |\Psi_\pm\rangle\ \text{Gaussian}
    \iff
    K|\psi_G\rangle=e^{i\theta}|\psi_G\rangle,
\end{equation}
for every post-selected branch with nonzero probability, where $\theta\in\mathbb{R}$. The condition on the right-hand side means that $K$ belongs to the projective stabilizer of the initial Gaussian state, $\operatorname{Stab}(|\psi_G\rangle)
    =
    \left\{
    U\in\mathcal{G}:
    U|\psi_G\rangle=e^{i\theta}|\psi_G\rangle
    \right\}$, 
where $\mathcal{G}$ denotes the group of Gaussian unitaries~\cite{Weedbrook2012,Serafini2017}. The criterion can therefore be stated as
\begin{equation}
    |\Psi_\pm\rangle\ \text{non-Gaussian}
    \iff
    K\notin\operatorname{Stab}(|\psi_G\rangle).
    \label{eq:NG_criterion}
\end{equation}
This is the first central result. It generalizes the single-mode example of Ref.~\cite{Koudia2021} to arbitrary Gaussian unitaries and multimode pure Gaussian inputs. It establishes that the relevant condition for generating non-Gaussianity is not simply $[U_A,U_B]\neq0$, but rather that their group commutator acts nontrivially on the initial state, beyond an overall phase. In other words, the two causal orders must produce physically distinct Gaussian states. Since $\kappa = \langle \psi_G\vert K\vert \psi_G\rangle$, the output is non-Gaussian precisely when $\vert \kappa \vert <1$. The criterion is exact, independent of the number of bosonic modes, and valid for arbitrary Gaussian unitary transformations.

A particularly useful formulation of this criterion follows from the symplectic representation of Gaussian operations~\cite{Simon1994,Arvind1995,Weedbrook2012,Serafini2017}. Introducing the quadrature vector
$\hat{\boldsymbol{\xi}}=
(\hat{x}_1,\hat{p}_1,\ldots,\hat{x}_N,\hat{p}_N)^T$,
the group commutator acts as the affine symplectic transformation
$K^\dagger\hat{\boldsymbol{\xi}}K
    =
    S_K\hat{\boldsymbol{\xi}}+\boldsymbol{\delta}_K$,
where $S_K\in\operatorname{Sp}(2N,\mathbb{R})$ and
$\boldsymbol{\delta}_K\in\mathbb{R}^{2N}$.
Denoting the displacement vector and covariance matrix of the initial Gaussian state by $\boldsymbol{d}_0$ and $V_0$, respectively, the state $K|\psi_G\rangle$ has moments
\begin{equation}
    \boldsymbol{d}_K=S_K\boldsymbol{d}_0+\boldsymbol{\delta}_K,
    \qquad
    V_K=S_KV_0S_K^T.
\end{equation}
Since a Gaussian state is uniquely determined by its first and second moments~\cite{Weedbrook2012}, Eq.~(\ref{eq:theorem}) becomes
\begin{equation}
    |\Psi_\pm\rangle\ \text{Gaussian}
    \iff
    \begin{cases}
    S_KV_0S_K^T=V_0,\\
    S_K\boldsymbol{d}_0+\boldsymbol{\delta}_K
        =\boldsymbol{d}_0.
    \end{cases}
    \label{eq:symplectic_criterion}
\end{equation}
This provides a directly applicable phase-space criterion for arbitrary multimode pure Gaussian inputs.

For instance, for a vacuum input, $V_0=\mathbb{I}/2$ and $\boldsymbol{d}_0=0$,
so that Eq.~(\ref{eq:symplectic_criterion}) reduces to $S_K S_K^T=\mathbb{I}$ and $\boldsymbol{\delta}_K=0$.
That is, $K$ must be a passive transformation, made of beam splitters and phase
shifts only, without squeezing or displacement~\cite{Arvind1995,Braunstein2005squeezing}.
Such a transformation leaves the vacuum unchanged, and the switch then produces
no non-Gaussianity. This illustrates why noncommutativity alone is not
sufficient: what matters is whether $K$ changes the input state, not merely
whether $U_A$ and $U_B$ commute.

An important consequence of this criterion is a direct connection between the non-Gaussianity of the conditional output and the entanglement generated between the control and target systems. Tracing out the target from Eq.~(\ref{bigPhi}), one can obtain the reduced state of the control qubit $\rho_c$ whose purity is given by $
\mathrm{Tr}(\rho_c^2)=(1+|\kappa|^2)/2$.
Since the joint state is pure, the control and target are entangled if and only if $|\kappa|<1$. Furthermore, by the Cauchy-Schwarz inequality, $|\kappa|=1$ holds precisely when $K|\psi_G\rangle=e^{i\theta}|\psi_G\rangle$. Combining this observation with Eq.~(\ref{eq:theorem}) and Hudson's theorem~\cite{Hudson1974,Soto1983}, we obtain the equivalence
\begin{equation}\label{eq:equivalence}
|\kappa|<1
\iff
W_{\Psi_\pm}< 0\mathrm{\; somewhere}.
\end{equation}
Thus, for pure Gaussian inputs and ideal Gaussian unitaries, control-target entanglement before post-selection is necessary and sufficient for Wigner negativity in both conditional outputs. The equivalence (\ref{eq:equivalence}) is qualitative: it determines whether Wigner negativity appears, not how much. This parallels results on conditional non-Gaussian state preparation, where correlations between the measured and the heralded systems are required to induce Wigner negativity remotely~\cite{Walschaers2017,WalschaersTreps2020,Walschaers2020PRXQ}.

While the stabilizer criterion is exact, further physical insight can be obtained from the Lie algebra of Gaussian transformations. Consider two weak Gaussian operations,
\begin{equation}
    U_A=e^{-i\epsilon H_A},
    \quad
    U_B=e^{-i\epsilon H_B},
    \quad \epsilon\ll1,
\end{equation}
where $H_A$ and $H_B$ are Hermitian generators at most quadratic in the quadrature operators. In the vicinity of the identity, we introduce the Hermitian generator $H_K$ through
\begin{equation}
    K=e^{-iH_K}.
\end{equation}
The Baker-Campbell-Hausdorff expansion~\cite{Lloyd1999, Hall2015} then yields
\begin{equation}\label{eq:Hk_first}
    H_K=
    -i\epsilon^2[H_A,H_B]
    +\mathcal{O}(\epsilon^3).
\end{equation}
Thus, to leading order, the group commutator is governed by the Lie bracket of the two Gaussian generators.

In this perturbative regime, the normalized antisymmetric branch satisfies
\begin{equation}
|\Psi_-\rangle \simeq
\frac{-i U_BU_AH_K|\psi_G\rangle}
{\sqrt{\langle\psi_G|H_K^2|\psi_G\rangle}},
\end{equation}
with a post-selection probability
$p_-=\langle\psi_G|H_K^2|\psi_G\rangle/4
+\mathcal{O}(H_K^4)$.
Although $H_K$ belongs to the Gaussian Lie algebra, its action as an operator on $|\psi_G\rangle$ is fundamentally different from the Gaussian unitary evolution $e^{-iH_K}|\psi_G\rangle$. In particular, the post-selected action of a quadratic generator can produce non-Gaussian components. As we show below, expressing $H_K$ in normal-ordered form reveals a direct connection between the Gaussian Lie bracket and effective single- and two-photon addition processes~\cite{Agarwal1991,Zavatta2004}.

\textit{Examples.} To identify the physical processes responsible for the
non-Gaussian output, we express the Lie-bracket generator
$H_K$ in terms of bosonic creation ($a^\dagger$) and annihilation ($a$) operators.
For $N$ target modes, any Hermitian Gaussian generator
$H_\mu$ ($\mu\in\{A,B\}$) admits the normal-ordered decomposition~\cite{Weedbrook2012,Serafini2017}
\begin{align}
H_\mu={}&c_\mu
 +\sum_j^N\bigl(h_{\mu,j}a_j^\dagger+h_{\mu,j}^*a_j\bigr)
 +\sum_{j,k}^N(A_\mu)_{jk}a_j^\dagger a_k\notag\\
&+\frac12\sum_{j,k}^N\bigl[
 (B_\mu)_{jk}a_j^\dagger a_k^\dagger
 +(B_\mu)_{jk}^*a_j a_k\bigr],
\label{eq:results_gaussian_generator}
\end{align}
where $c_\mu\in\mathbb R$, $A_\mu=A_\mu^\dagger$, and
$B_\mu=B_\mu^T$. The vectors $h_\mu$ describe displacements,
the Hermitian matrices $A_\mu$ generate number-conserving (passive)
transformations, and the symmetric matrices $B_\mu$ generate
squeezing~\cite{Braunstein2005squeezing}. Since quadratic
bosonic operators close under
commutation~\cite{Arvind1995,Serafini2017}, $H_K$ has the same form, with coefficients
$c_K$, $h_K$, $A_K$, and $B_K$.

For a vacuum input, the terms containing only annihilation
operators, as well as $a_j^\dagger a_k$, vanish. Thus,
\begin{multline}
H_K|0\rangle=c_K|0\rangle
 +\sum_j h_{K,j}a_j^\dagger|0\rangle\\
+\frac12\sum_{jk}(B_K)_{jk}
 a_j^\dagger a_k^\dagger|0\rangle.
\label{eq:results_HK_vacuum}
\end{multline}
To leading order in the weak-switch limit, the normalized
antisymmetric output becomes (up to a global phase)
$\vert\Psi_-\rangle \sim
U_BU_A H_K|0\rangle$.
Therefore, the weak
switch yields a superposition of vacuum, single-photon, and
two-photon components. The scalar term $c_K$ is a vacuum
residue: by itself it can give a nonzero measurement probability without
producing any non-Gaussian excitation. The parts that generate non-Gaussian states are precisely $h_K$ and
$B_K$. The weak switch thus acts as an effective coherent single- or two-photon addition~\cite{Agarwal1991,Zavatta2004}, followed by the Gaussian unitary $U_BU_A$. Here, ``photon addition'' refers to the action of $a_j^\dagger$ on the target
mode. 

\begin{figure}[!t]
    \centering
    \includegraphics[width=\columnwidth]{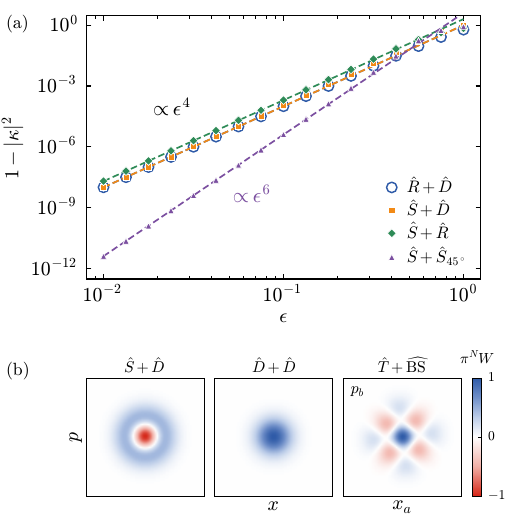}
    \caption{\textbf{Lie-algebraic structure of the weak switch.}
(a)~Exact non-Gaussianity indicator $1-|\kappa|^2$ for $U_{A,B}=\exp(-i\epsilon H_{A,B})$,
with the generators of standard Gaussian operations and $r=\theta=\alpha=1$, compared with the
leading order of the BCH expansion (dashed lines). When the Lie bracket contains a displacement or a squeezing part, $1-\vert \kappa\vert^2$ scales as $\epsilon^4$.
For two squeezers with axes separated by $45^\circ$, the bracket (\ref{eq:Hk_first}) is passive and leaves the vacuum invariant, so that $1-|\kappa|^2$ only starts at order $\epsilon^6$.
(b)~Wigner functions of $(U_BU_A)^\dagger|\Psi_-\rangle\propto(K-\mathbb{I})|0\rangle$ at
$\epsilon=0.2$, in units $\pi^{-N}$ for $N$ modes. The Lie bracket yields a single-photon state ($\hat S+\hat D$), leaves the vacuum ($\hat D+\hat D$, with $\alpha_1 =1$ and $\alpha_2 =i$), or yields a two-mode two-photon NOON state ($\hat{T} + \widehat{BS}$, cut at $p_a=x_b=0$). For each panel, the fidelity with the target state is $>0.94$.}
    \label{fig:2}
\end{figure}

Three examples illustrate the distinction. We use the generators $H_S={ir}(a^{\dagger2}-a^2)/2$, $H_D=\alpha a^\dagger+\alpha^*a$ and
$H_R=\theta\,a^\dagger a$ of squeezing, displacement and phase-space rotation, and denote by
$\hat S_{45^\circ}$ the squeezer generated by $r(a^{\dagger2}+a^2)/2$. Considering a quantum switch of a squeezing operation ($H_A=H_S$) and a displacement ($H_B=H_D$), the leading generator is
\begin{equation}
H_K=-\epsilon^2r\bigl(\alpha^*a^\dagger+\alpha a\bigr)
+\mathcal{O}(\epsilon^3).
\label{eq:results_squeeze_displace}
\end{equation}
It consequently yields a single-photon state,
$H_K|0\rangle\propto|1\rangle$, whose Wigner function is negative at the origin~\cite{Lvovsky2001}. In the language of the stellar representation~\cite{Chabaud2020}, the leading-order output approaches a Gaussian unitary acting on a core state of stellar rank one.

A second example shows why noncommutativity alone is not sufficient. For two
displacements, $H_A=\alpha_1a^\dagger+\alpha_1^*a$ and
$H_B=\alpha_2a^\dagger+\alpha_2^*a$, the commutator
$[H_A,H_B]=\alpha_1^*\alpha_2-\alpha_1\alpha_2^*$ is a pure imaginary number.
This holds at all orders: displacements form the Heisenberg--Weyl group~\cite{Perelomov1986}, so $K$
is a global phase $e^{i\varphi}$. The operations do not commute, yet $K$ lies in
the stabilizer of every state. Both conditional outputs are then identical to
the coherent state $U_BU_A|0\rangle$. Only the scalar term $c_K$ contributes: it changes the outcome probabilities but produces no non-Gaussianity.

A third example is genuinely multimode. For two modes $a$ and $b$, consider a two-mode squeezer, $H_A \equiv H_T = ir(a^\dagger b^\dagger - ab)$, and a beam splitter, $H_B\equiv H_{BS}=\theta(a^\dagger b + ab^\dagger )$. The leading operator is 
\begin{equation}\label{eq:results_tms_bs}
    H_K = -\epsilon^2 r\theta(a^{\dagger 2} + a^2 + b^{\dagger 2} + b^2 ) + \mathcal{O}(\epsilon^3),
\end{equation}
that is, local squeezing of both modes along the same axis. Thus $H_K\vert 0,0\rangle \propto (\vert 2,0\rangle + \vert 0,2\rangle)/\sqrt{2}$, a two-photon NOON state, and $1-\vert \kappa\vert ^2 \simeq 4r^2\theta^2\epsilon^4$ (see Appendix \ref{app:exemples}).

Figure~\ref{fig:2} tests this perturbative picture against the exact switch. We denote by $\hat S, \hat R$, $\hat D$, $\hat T$ and $\widehat{BS}$ the operators performing, respectively, an operation of squeezing, rotation, displacement, two-mode squeezing and beam splitting. Since
$H_K=\mathcal{O}(\epsilon^2)$, Eqs.~(\ref{eq:Hk_first}) and~(\ref{eq:results_HK_vacuum}) predict that the non-Gaussianity indicator $1-|\kappa|^2$ scales
as $\epsilon^4$ whenever the bracket has a displacement ($h_K$) or squeezing ($B_K$) part, the
scalar term $c_K$ only contributing a phase to $\kappa$. This is the case for $\hat S+\hat D$,
$\hat R+\hat D$ and $\hat S+\hat R$, for which the exact $1-|\kappa|^2$ follows the
leading-order prediction over several decades before saturating for $\epsilon\approx1$
(see Fig.~\ref{fig:2}(a)). Two squeezers with axes separated by $45^\circ$ provide a more subtle case.
Their bracket, $H_K=-\epsilon^2r^2(2a^\dagger a+1)+\mathcal{O}(\epsilon^3)$, is passive, so the operations
do not commute but $K$ stabilizes the vacuum at leading order. The leading contribution to the non-Gaussianity indicator therefore arises from the next term of the BCH expansion, $\epsilon^3[H_A+H_B,[H_A,H_B]]/2$, which
contains a squeezing part, and scales as $\epsilon^6$. Removing the Gaussian unitary $U_BU_A$
reveals the state $(K-\mathbb{I})|0\rangle$ yielded by the bracket (see Fig.~\ref{fig:2}(b)): a
single-photon state for $\hat S+\hat D$, the vacuum
for two displacements, and a two-photon NOON state for $\hat T+\widehat{\mathrm{BS}}$, in agreement with Eqs.~(\ref{eq:results_squeeze_displace}) and~(\ref{eq:results_tms_bs}).

\textit{Conclusion.} We have shown that a quantum switch of two Gaussian
unitaries produces non-Gaussian states if and only if their group commutator
lies outside the stabilizer of the input state. This criterion is exact, holds
for any number of modes, and can be tested directly in phase space. It shows
that noncommutativity alone is not sufficient. Wigner negativity in the
post-selected outputs is equivalent to control-target entanglement, so the
non-Gaussian resource lies in the hybrid qubit-CV correlations created by the
switch. In the weak-operation limit, the Lie bracket of the generators acts as
effective single- or two-photon addition. Together, these results turn the switch into a design tool: the choice of Gaussian operations determines both whether non-Gaussianity appears and which form it takes.

Our work opens several directions. It remains to determine how much of the
link between entanglement and Wigner negativity survives losses and mixed
inputs. Switching more than two operations gives access to products of their
generators, which could yield cores of higher stellar rank. The joint state of
Eq.~(\ref{bigPhi}) is also a hybrid qubit-CV entangled state~\cite{Jeong2014,Morin2014},
and $1-|\kappa|^2$ provides an interferometric probe of the noncommutativity
of Gaussian operations, extending earlier tests of bosonic commutation
rules~\cite{Parigi2007,Zavatta2009}.
\\

\textit{Acknowledgments.} The authors acknowledge funding from the European Union’s Horizon Europe
Framework Programme (EIC Pathfinder Challenge project Veriqub) under Grant Agreement No. 101114899, and by Plan France 2030 through the project
OQuLus (ANR-22-PETQ-0013).
\\

\textit{AI disclosure.}
The authors acknowledge the use of Claude AI (Anthropic) to assist with manuscript preparation and the development and verification of mathematical proofs. The research question and approach were fully developed by the authors, who take full responsibility for the results presented in the manuscript.

%
\newpage
\appendix

\section{Superpositions of pure Gaussian states}
The Bargmann representation maps a pure $N$-mode state to an entire function of $\bm z\in\mathbb C^N$ \cite{Bargmann1961, Chabaud2020, Chabaud2022}. A normalizable pure Gaussian state has the form
\begin{equation}
 F_G(\bm z)=C\exp\!\left[\frac12\bm z^\trans M\bm z+\bm b^\trans\bm z\right]
 \label{eq:Bargmann}
\end{equation}
where $ C\ne0$ and $M=M^\trans$. In particular, a pure Gaussian function never vanishes anywhere in $\mathbb C^N$. This necessary property is all that is needed below.

\textbf{Lemma.} Let $\ket{g_1}$ and $\ket{g_2}$ be nonzero pure Gaussian vectors, and let $c_1,c_2\ne0$. Then $c_1\ket{g_1}+c_2\ket{g_2}$ is either a pure Gaussian vector or the zero vector if and only if $\ket{g_1}$ and $\ket{g_2}$ are proportional.

\emph{Proof.} Write $F_j(\bm z)=C_j\exp[q_j(\bm z)]$, where $q_j$ is a polynomial of degree at most two. The superposition has Bargmann function
\begin{equation}
F(\bm z)=c_1C_1e^{q_1(\bm z)}\left[1+\gamma e^{q(\bm z)}\right],
\label{eq:BargmannSum}
\end{equation}
with $\gamma=c_2C_2/c_1C_1\ne0$ and $
q=q_2-q_1$. If $F$ were the null vector, $1 + \gamma \exp(q)=0$ would force $q$ to be constant.  In the case of $q$ being constant, $F_2$ and $F_1$ are proportional: their sum is thus Gaussian unless it vanishes identically. Conversely, suppose $q$ is nonconstant. One can choose a complex affine line $\bm z=\bm z_0+t\bm u$ along which $P(t)=q(\bm z_0+t\bm u)$ is a nonconstant one-variable polynomial. For any $m\in\mathbb Z$, the equation
\begin{equation}
P(t)=\log(-\gamma^{-1})+2\pi i m
\label{eq:zeroeq}
\end{equation}
has a solution $t\in\mathbb C$, by the fundamental theorem of algebra. At the corresponding $\bm z$, the square bracket in Eq.~\eqref{eq:BargmannSum} vanishes. Therefore $F$ has a zero and cannot represent a nonzero pure Gaussian state. This establishes the converse. 

\section{Control-target entanglement and conditional Wigner negativity}
Tracing the target in Eq.~\eqref{bigPhi}, the density operator of the control is
\begin{equation}
\rho_c=\frac12\begin{pmatrix}1&\kappa\\\kappa^*&1\end{pmatrix},
\label{eq:rhoc}
\end{equation}
where $\lambda_\pm(\rho_c)=(1\pm|\kappa|)/2$, leading to $
\Tr\rho_c^2=(1+|\kappa|^2)/2$. The joint state is pure. Thus it is separable exactly when the reduced control state is pure, giving
\begin{equation}
\ket\Phi\ \text{entangled}
\quad\Longleftrightarrow\quad |\kappa|<1.
\label{eq:entcrit}
\end{equation}
By Cauchy--Schwarz, $|\kappa|=1$ holds if and
only if $\hat K\ket{\psi_G}$ is proportional to $\ket{\psi_G}$.
Together with Eq.~\eqref{eq:theorem}, this implies that if $|\kappa|<1$ then $
\ket{\Psi_\pm}$ are both pure non-Gaussian states. Hudson's theorem and its multimode extension then imply, for each outcome of nonzero probability,
\begin{equation}
|\kappa|<1
\iff
\begin{cases}
\exists\,\boldsymbol{\xi}_+ :
W_{\Psi_+}(\boldsymbol{\xi}_+)<0,\\
\exists\,\boldsymbol{\xi}_- :
W_{\Psi_-}(\boldsymbol{\xi}_-)<0.
\end{cases}
\label{eq:Hudson}
\end{equation}
This establishes an exact equivalence between control--target
entanglement and Wigner negativity in both post-selected outputs,
for the ideal pure Gaussian input and unitary switch considered here.
The equivalence need not hold for mixed inputs or decohered control.
Importantly, $1-|\kappa|^2$ is an exact indicator of whether the
conditional outputs are Gaussian or non-Gaussian, but not a
quantitative measure of Wigner negativity or non-Gaussianity.

\section{Weak Gaussian operations and the BCH expansion}
Let $\hat U_{\mu}=\exp(-i\epsilon\hat H_\mu)$ for $\mu \in\{A,B\}$ and $\epsilon \ll 1$,
where $\hat H_A,\hat H_B$ are Hermitian Gaussian generators independent of $\epsilon$. Using the definition of operator $K$,
\begin{equation}
\hat K=e^{i\epsilon\hat H_A}e^{i\epsilon\hat H_B}
 e^{-i\epsilon\hat H_A}e^{-i\epsilon\hat H_B}.
\end{equation}
On the locally continuous branch of the logarithm, we define $\hat K=e^{-i\hat H_K}$. The group-commutator BCH formula gives
\begin{equation}
\log\hat K=-\epsilon^2[\hat H_A,\hat H_B]
-\frac{i\epsilon^3}{2}
[\hat H_A+\hat H_B,[\hat H_A,\hat H_B]]+\mathcal{O}(\epsilon^4),
\label{eq:BCHlog}
\end{equation}
so that
\begin{align}
\hat H_K&=\epsilon^2\hat G_2+\epsilon^3\hat G_3+ \mathcal{O}(\epsilon^4),
\label{eq:HKExpansion}
\end{align}
with $\hat G_2 =-i[\hat H_A,\hat H_B]$ and $
\hat G_3=[\hat H_A+\hat H_B,[\hat H_A,\hat H_B]]/2.$

\section{Explicit single- and two-mode examples and leading-order scaling}\label{app:exemples}
Throughout this section the input is $\ket0$ in single-mode cases and $\ket{0,0}$ for the two-mode case, and $\hat U_\mu=e^{-i\epsilon\hat H_\mu}$. The following Hermitian generators reproduce the operator conventions used for the examples in the main text:
\begin{align}
&\hat H_S=ir(\hat a^{\dagger2}-\hat a^2)/2,\\
&\hat H_R=\theta\hat a^\dagger\hat a,\\
&\hat H_D(\alpha)=\alpha\hat a^\dagger+\alpha^*\hat a,
\label{eq:examples}
\end{align}
where $r,\theta\in\mathbb R$ and $\alpha\in\mathbb C$.

\subsection{Squeezing and displacement: single-photon state}
Considering $(\hat H_A,\hat H_B)=(\hat H_S,\hat H_D)$, operator $\hat{G}_2$ takes the form
\begin{equation}
\hat G_2=-r(\alpha^*\hat a^\dagger+\alpha\hat a),\qquad
\hat G_2\ket0=-r\alpha^*\ket1.
\label{eq:SD}
\end{equation}
The antisymmetric branch approaches a single-photon state, up to the overall Gaussian transformation. Its exact non-Gaussianity indicator satisfies
\begin{equation}
1-|\kappa|^2=r^2|\alpha|^2\epsilon^4+\mathcal{O}(\epsilon^5).
\label{eq:SDscale}
\end{equation}

\subsection{Rotation and displacement: single-photon state}
Choose $(\hat H_A,\hat H_B)=(\hat H_R,\hat H_D)$. Directly,
\begin{equation}
\hat G_2=-i\theta(\alpha\hat a^\dagger-\alpha^*\hat a),\qquad
\hat G_2\ket0=-i\theta\alpha\ket1,
\label{eq:RD}
\end{equation}
and hence
\begin{equation}
1-|\kappa|^2=\theta^2|\alpha|^2\epsilon^4+\mathcal{O}(\epsilon^5).
\label{eq:RDscale}
\end{equation}

\subsection{Squeezing and rotation: two-photon state}
For $(\hat H_A,\hat H_B)=(\hat H_S,\hat H_R)$, one has
\begin{equation}
\hat G_2=-r\theta(\hat a^{\dagger2}+\hat a^2),\qquad
\hat G_2\ket0=-\sqrt2\,r\theta\ket2,
\label{eq:SR}
\end{equation}
leading to
\begin{equation}
1-|\kappa|^2=2r^2\theta^2\epsilon^4+\mathcal{O}(\epsilon^5).
\label{eq:SRscale}
\end{equation}

\subsection{Two displacements: exactly Gaussian output}
For two displacement generators $\hat H_D(\alpha_1)$ and $\hat H_D(\alpha_2)$,
\begin{equation}
[\hat H_D(\alpha_1),\hat H_D(\alpha_2)]
=\alpha_1^*\alpha_2-\alpha_1\alpha_2^*
=2i\operatorname{Im}(\alpha_1^*\alpha_2)\Id.
\label{eq:DDbracket}
\end{equation}
The commutator is central, and all higher nested commutators vanish. Therefore the \emph{exact} group commutator is
\begin{equation}
\hat K=e^{-i\epsilon^2c_2}\Id,
\qquad c_2=2\operatorname{Im}(\alpha_1^*\alpha_2),
\label{eq:DDK}
\end{equation}
so that $|\kappa|=1$.
Both nonvanishing conditional states are Gaussian and proportional to the same displaced vacuum. This example shows that a nonzero commutator and a nonzero antisymmetric-branch probability do not imply non-Gaussianity.

\subsection{Two squeezers with relative axes of $45^\circ$: $\epsilon^6$ scaling}
Take
\begin{equation}
\hat H_A=\frac{ir}{2}(\hat a^{\dagger2}-\hat a^2),
\qquad \hat H_B=\frac r2(\hat a^{\dagger2}+\hat a^2).
\label{eq:SS}
\end{equation}
Their squeezing axes differ by $45^\circ$ in phase space. Using $[\hat a^2,\hat a^{\dagger2}]=4\hat a^\dagger\hat a+2$, one obtains
\begin{equation}
\hat G_2=-r^2(2\hat a^\dagger\hat a+1),\qquad
\hat G_2\ket0=-r^2\ket0.
\label{eq:SSG2}
\end{equation}
The leading commutator is nonzero but passive (apart from a scalar). The next BCH term is
\begin{align}
&\hat G_3=r^3\left[(-1+i)\hat a^{\dagger2}+(-1-i)\hat a^2\right],\\
&\hat G_3\ket0=\sqrt2\,r^3(-1+i)\ket2.
\label{eq:SSG3}
\end{align}
Consequently, the leading contribution to $1-\vert\kappa\vert^2$ arises from the $\epsilon^3$ order:
\begin{equation}
1-|\kappa|^2=4r^6\epsilon^6+\mathcal{O}(\epsilon^7).
\label{eq:SSscale}
\end{equation}

\subsection{Two-mode squeezing and beam splitter: NOON state}
For $(\hat{H}_A,\hat{H}_B) = (\hat{H}_{T},\hat{H}_{BS})$, with
\begin{align}
    \hat{H}_{T} = ir(\hat{a}^\dagger \hat{b}^\dagger - \hat{a}\hat{b}),\\
    \hat{H}_{BS} = \theta(\hat{b}^\dagger\hat{a}+\hat{a}^\dagger b),
\end{align}
one has
\begin{equation}
    \hat{G}_2 =-r\theta(\hat{a}^{\dagger 2} + \hat{b}^{\dagger2} + \hat{a}^{2} + \hat{b}^{2})
\end{equation}
and therefore
\begin{equation}
    \hat{G}_2\vert 0,0\rangle  = - \sqrt{2}r\theta\left(\vert 2,0\rangle + \vert 0,2\rangle  \right)
\end{equation}
leading to 
\begin{equation}
    1-\vert \kappa \vert ^2 = 4r^2\theta^2 \epsilon^4 + \mathcal{O}(\epsilon^5).
\end{equation}
The normalized antisymmetric output thus approaches a two-photon NOON state in the weak operation limit.

\begin{table}[t]
\caption{Leading non-Gaussianity indicator $1-|\kappa|^2$ for single-mode and two-mode vacuum inputs and weak operations $U_\mu=\exp(-i\epsilon H_\mu)$.}
\label{tab:scales}
\begin{ruledtabular}
\begin{tabular}{lll}
Operations & Leading $1-|\kappa|^2$ & Leading excitation\\
\hline
\\
$S+D$ & $r^2|\alpha|^2\epsilon^4$ & $\ket1$\\
$R+D$ & $\theta^2|\alpha|^2\epsilon^4$ & $\ket1$\\
$S+R$ & $2r^2\theta^2\epsilon^4$ & $\ket2$\\
$D+D$ & $0$ exactly & None\\
$S+S_{45}$ & $4r^6\epsilon^6$ & $\ket2$ at order $\epsilon^3$\\
$T + BS$ & $4r^2\theta^2 \epsilon^4$ & $\vert 2,0\rangle + \vert 0,2\rangle$
\end{tabular}
\end{ruledtabular}
\end{table}

\end{document}